\documentclass[aps,prb,twocolumn,superscriptaddress,amsmath,amssymb,floatfix]{revtex4-2}

\usepackage{graphicx}
\usepackage{bm}
\usepackage{booktabs}
\usepackage{hyperref}
\hypersetup{colorlinks=true,linkcolor=magenta,citecolor=magenta,urlcolor=magenta}
\newcommand{\Pt}{Pt$_2$HgSe$_3$}
\newcommand{\dcpl}{\Delta_{{CPL}}}
\newcommand{\lso}{\lambda_{{SO}}}
\newcommand{\hv}{\hbar v_F}

\begin{document}
	
	\title{Charge and spin Hall viscosities of light-driven monolayer jacutingaite\\ Pt$_2$HgSe$_3$: Dirac-mass resolution beyond the Hall conductivity}
	
	\author{Tran C. Phong}
\email{Email: trancongphong@tdtu.edu.vn}
\address{Atomic Molecular and Optical Physics Research Group, Institute for Advanced Study in Technology, Ton Duc Thang University, Ho Chi Minh City, Vietnam}
	\address{Faculty of Electrical and Electronics Engineering, Ton Duc Thang University, Ho Chi Minh City, Vietnam}
	\author{Le T. T. Phuong}
	\email{Corresponding author: lttphuong@hueuni.edu.vn}
	\address{Faculty of of Physics, University of Education, Hue University, Hue 530000, Vietnam}	
	
	\date{\today}
	
	\begin{abstract}
		We compute the charge and spin Hall viscosities of monolayer jacutingaite (Pt$_2$HgSe$_3$), a large-gap Kane--Mele quantum spin Hall (QSH) insulator, under a perpendicular gate field and off-resonant circularly polarized light. Closed-form Kubo results for each spin--valley Dirac flavor show that, unlike the quantized Hall conductivity, the Hall viscosities are not piecewise constant: their cutoff-independent part is a sum of Chern numbers weighted by the squared Dirac masses. This has three consequences. First, inside the QSH phase, where the dc Hall conductivity vanishes, the charge Hall viscosity grows linearly with the light-induced Haldane mass and reverses sign with helicity, so weak, experimentally accessible drives already produce an odd viscosity. Second, the Hall viscosities are continuous across every topological transition. The transitions appear instead as jumps in their second derivatives with respect to gate and light, fixed exactly by the changes of the total, spin and valley Chern numbers. Rashba coupling shifts the transition between the QSH and trivial phases to weaker gate fields and makes this jump non-quantized. Third, in doped samples, the dependence of the charge (spin) Hall viscosity on the chemical potential gives a cutoff-free measure of the Floquet mass (the intrinsic spin--orbit coupling). We also show that the strain-induced pseudo-gauge field of the honeycomb lattice adds a contribution proportional to the Chern number. This contribution dominates the phonon Hall viscosity probed by surface acoustic waves, so phonon and electron-fluid probes measure different quantities. The results apply to all buckled honeycomb QSH insulators. Compared with silicene, germanene and stanene, Pt$_2$HgSe$_3$ gives the largest mass-resolved signal.
	\end{abstract}
	
	\maketitle
	{\allowdisplaybreaks
	\section{Introduction}\label{sec:intro}
	
	Time-reversal ($\mathcal{T}$) breaking two-dimensional (2D) quantum fluids support a nondissipative stress response to time-dependent shear, the Hall (odd) viscosity $\eta^c_H$~\cite{Avron1995,Read2009,Read2011,Bradlyn2012}. For Galilean-invariant quantum Hall states, $\eta^c_H$ is fixed by the orbital spin per particle and enters the $q^2$ correction (with wave vector $q$) of the Hall conductivity~\cite{Read2009,Read2011,Hoyos2012,Bradlyn2012}. It has been extracted from viscous electron flow in graphene in a magnetic field~\cite{Berdyugin2019}. In band insulators the situation is less clean. For a massive Dirac fermion, $\eta^c_H$ depends on the ultraviolet cutoff, and only differences between phases carry low-energy information~\cite{Hughes2011,Hughes2013,Matthaiakakis2026}. Lattice models were treated in Ref.~\cite{Shapourian2015}, and point-group anisotropy in Ref.~\cite{Rao2020}.
	
	In Dirac crystals, strain also enters through bond-length-induced pseudo-gauge fields~\cite{deJuan2012,Yarmohammadi2016}, which produce  an ``electronic'' Hall viscosity proportional to the Hall conductivity~\cite{Cortijo2016,Selch2026}. For $\mathcal{T}$-invariant 2D topological insulators, Kimura introduced a spin analog, the spin Hall viscosity $\eta_H^s$~\cite{Kimura2021}. Valley-resolved viscosities of gapped graphene were analyzed recently~\cite{Shu2026}, and phonon Hall viscosity has been proposed as a probe of altermagnetism~\cite{Jang2026}.
	
	Monolayer jacutingaite, Pt$_2$HgSe$_3$, is a natural platform to bring these ideas to a quantum spin Hall (QSH) insulator. Its Hg atoms form a buckled honeycomb lattice with Kane--Mele~\cite{Kane2005a,Kane2005b} spin-orbit coupling $\lso\approx81$~meV~\cite{Marrazzo2018}, and STM shows a large QSH gap~\cite{Kandrai2020,Basnet2026}. A perpendicular field produces a staggered potential $\Delta_z$~\cite{Bui_2018,10.1039/c9cp04719k}, and off-resonant circularly polarized light (CPL) produces a valley-odd Haldane mass $\dcpl$~\cite{Haldane1988,Oka2009,Kitagawa2011,Ezawa2013,Yarmohammadi2023SnTe,Yarmohammadi2025AM,yarmohammadi2026optopiezoanomaloushalleffectdiagnosing}. Together they generate QSH, quantum anomalous Hall (QAH), spin-polarized QAH (SP-QAH), and trivial band-insulator (BI) phases~\cite{Ezawa2013,Alipourzadeh2023,Yarmohammadi2025}. Charge, spin, valley, magneto-optical, Edelstein, and Ruderman-Kittel-Kasuya-Yosida responses of this system have been studied~\cite{Alipourzadeh2023,Shah2025,Bau2025,Vargiamidis2022,Yarmohammadi2025}, but its viscoelastic response has not. The Floquet--Kane--Mele model here is also introduced for silicene~\cite{Ezawa2013}, so our results apply to the whole family of buckled honeycomb QSH insulators, including silicene, germanene and stanene~\cite{LiuJiangYao2011}. The material enters only through $\lso$, Fermi velocity and lattice constant. We focus on \Pt\, as it exhibits the largest signal among these candidates.
	
	Here we compute the charge and spin Hall viscosities, $\eta^c_H$ and $\eta_H^s$, of light-driven monolayer jacutingaite Pt$_2$HgSe$_3$. We ask which information they carry that the Hall conductivities do not. The answer is the Dirac masses themselves. The Hall conductivity counts each flavor by its Chern number $C_{\tau s}$, with valley (spin) index $\tau$ ($s$), whereas the cutoff-independent part of the Hall viscosity weights $C_{\tau s}$ by the squared mass $m_{\tau s}^2$. As a result, $\eta^c_H$ is finite and helicity-odd deep inside the QSH phase, which is the only phase reachable with realistic light intensities. The transitions are encoded, in a quantized way, in the curvature of $\eta$, not in $\eta$ itself.
	
	The paper is organized as follows. Section~\ref{sec:model} introduces the Floquet--Kane--Mele model of monolayer Pt$_2$HgSe$_3$ and its phase diagram. Section~\ref{sec:strain} describes the two strain couplings and gives the Kubo formulas for $\eta^c_H$ and $\eta^s_H$. Section~\ref{sec:results} presents closed-form results, the line cut and the phase-diagram maps, the effect of Rashba coupling, the doped regime, and the lattice (phonon) Hall viscosity. Section~\ref{sec:conclusions} discusses experimental routes and concludes. Appendices~\ref{app:H}, \ref{app:C}, and \ref{app:eta} derive the effective Hamiltonian, the flavor Chern numbers, and the single-flavor Hall viscosity.
	
	\section{Model}\label{sec:model}
	
	Near the Dirac cones $\mathbf K_\tau$ ($\tau=\pm1$), the effective Floquet--Kane--Mele Hamiltonian of gated monolayer Pt$_2$HgSe$_3$ under circularly polarized light (Fig.~\ref{fig:schematic}), in the basis $\{A\!\uparrow,A\!\downarrow,B\!\uparrow,B\!\downarrow\}$, reads~\cite{Ezawa2013,Alipourzadeh2023,Marrazzo2018} (derivation in Appendix~\ref{app:H})
	\begin{subequations}\label{eq:H}
		\begin{align}
			H_\tau(\mathbf k) &= \hv\,(\tau k_x\sigma_x + k_y\sigma_y) + \tau\lso\,\sigma_z s_z \notag\\
			&\quad + (\Delta_z+\tau\dcpl)\,\sigma_z + \lambda_R\,(\tau\sigma_x s_y-\sigma_y s_x), \label{eq:Ha}\\
			\dcpl &= -\xi\,\frac{(eA_0v_F)^2}{\hbar\Omega}=-\xi\,\frac{(eE_0\,\hv)^2}{(\hbar\Omega)^3},\label{eq:Hc}
		\end{align}
	\end{subequations}
	where $v_F\simeq3\times10^5$~m/s~\cite{Shah2025} is the Fermi velocity ($\hv=2.0$~eV\,\AA), $\sigma_i$ ($s_i$) act on sublattice (spin), $\xi=\pm1$ is the helicity of $\mathbf A(t)=A_0(\cos\Omega t,\xi\sin\Omega t)$, and $E_0=A_0\Omega$ and $\Omega$ are the field amplitude and frequency~\cite{Bukov2015}. The lattice constant is $a_0=7.35$~\AA~\cite{Vymazalova2012}, so that $|\mathbf K_\tau|=4\pi/3a_0$ and the Hg--Hg distance is $a_0/\sqrt3$. 
	
	The last term of Eq.~\eqref{eq:Ha} is the Kane--Mele Rashba coupling. The freestanding monolayer is centrosymmetric, so $\lambda_R=0$; the gate field (or a substrate) that produces $\Delta_z$ also produces $\lambda_R\propto E_z$~\cite{Yarmohammadi2025AM}. Near $\mathbf K_\tau$ the Dirac velocity operator is $\mathbf v=v_F(\tau\sigma_x,\sigma_y)$, so this term is the Dirac form of the usual Rashba coupling $\propto(\mathbf v\times\mathbf s)_z$; the free-electron form $(k_xs_y-k_ys_x)$ follows from it only for $\mathbf v=\hbar\mathbf k/m$. Here $S_z=(\hbar/2)\,\sigma_0 s_z$ is the out-of-plane spin, and all terms except the Rashba coupling commute with it. We include $\lambda_R$ for one purpose: to test whether the spin Hall viscosity stays useful when $S_z$ is not conserved. To avoid Rashba--drive cross terms (Appendix~\ref{app:H}), all results with $\lambda_R\neq0$ are computed at $\dcpl=0$, where Eq.~\eqref{eq:H} is static and exact within the Dirac model. The values used, $\lambda_R\le60$~meV, are generous upper bounds. 
	
	Equation~\eqref{eq:Hc} requires $\hbar\Omega$ to exceed the width of the low-energy Kane--Mele manifold, not just $\lso$. For $\hbar\Omega=1.5$~eV and $E_0=0.5$--$1$~GV/m, Eq.~\eqref{eq:Hc} gives $|\dcpl|\approx3$--$12$~meV. These fields correspond to peak intensities of about $0.03$--$0.13$~TW/cm$^2$, which are accessible with sub-picosecond pulses. Photocarrier populations, which dominate the light-induced Hall effect of graphene~\cite{Sato2019}, are neglected; this assumes a Floquet steady state with equilibrium-like occupation.\begin{figure}[t]
		\centering
		\includegraphics[width=0.9\linewidth]{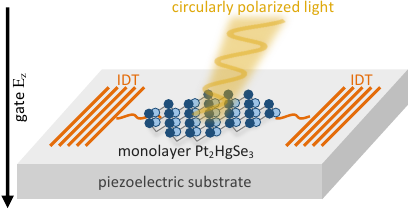}
		\caption{Proposed setup: gated monolayer Pt$_2$HgSe$_3$ on a piezoelectric substrate, driven by off-resonant CPL. Interdigital transducers (IDTs) launch surface acoustic waves that impose a shear strain rate.}
		\label{fig:schematic}
	\end{figure}

	For $\lambda_R=0$, $S_z$ is conserved and Eq.~\eqref{eq:H} splits into four Dirac flavors with masses and Chern numbers (derivation in Appendix~\ref{app:C})
	\begin{equation}
		m_{\tau s}=\tau s\lso+\Delta_z+\tau\dcpl,\qquad C_{\tau s}=\tfrac{\tau}{2}\,\mathrm{sgn}\,m_{\tau s}.
		\label{eq:mass}
	\end{equation}
	The total, spin, and valley Chern numbers are $C=\sum C_{\tau s}$, $C_s=\sum sC_{\tau s}$, and $C_v=\sum\tau C_{\tau s}$, with $\sigma_{xy}=Ce^2/h$ (sign convention of Appendix~\ref{app:C}). The gap closes on the lines $|\Delta_z\pm\dcpl|=\lso$, which separate the QSH ($C=0$, $C_s=2$), SP-QAH ($C=\pm1$, $C_s=1$), QAH ($C=\pm2$, $C_s=0$), and BI ($C=C_s=0$) phases~\cite{Ezawa2013,Alipourzadeh2023}. Since $|\dcpl|\ll\lso$ for realistic drives, light alone leaves the system in the QSH phase. Near the gate-driven transition, $|\Delta_z|\to\lso$, weak light switches QSH$\leftrightarrow$SP-QAH. The same gate-driven sequence of phases occurs in silicene and germanene~\cite{Ezawa2013,Yarmohammadi2017}. For $\lambda_R\neq0$ and $\dcpl=0$, diagonalizing at $\mathbf k=0$ gives the QSH--BI boundary
	\begin{equation}\label{eq:dzc}
		\Delta_z^c(\lambda_R)=\lso-\lambda_R^2/\lso.
	\end{equation}Rashba coupling also breaks particle-hole symmetry, so we fix the filling at two bands instead of setting $\mu=0$.\begin{table*}[t]
		\caption{Cutoff-independent Hall viscosities, Eqs.~\eqref{eq:univ} and \eqref{eq:univs}, for $\Delta_z,\dcpl\ge0$ and $\mu$ in the gap, in units of $\hbar/[4\pi(\hv)^2]$. The other quadrants follow from $\eta^c_H$ being odd and $\eta_H^s$ even in $\dcpl$, and both being even in $\Delta_z$.}
		\label{tab:univ}
		\begin{ruledtabular}
			\begin{tabular}{lccc}
				Phase & $(C,C_s,C_v)$ & $\eta_H^{c,\rm univ}$ & $\eta_H^{s,\rm univ}$\\
				\hline
				QSH & $(0,2,0)$ & $-4\lso\dcpl$ & $-2(\lso^2+\Delta_z^2+\dcpl^2)$\\
				SP-QAH & $(1,1,1)$ & $-[(\Delta_z+\dcpl)^2+\lso^2-2\lso(\Delta_z-\dcpl)]$ & $-[(\Delta_z-\dcpl)^2+\lso^2+2\lso(\Delta_z+\dcpl)]$\\
				QAH & $(2,0,0)$ & $-2(\lso^2+\Delta_z^2+\dcpl^2)$ & $-4\lso\dcpl$\\
				BI & $(0,0,2)$ & $-4\Delta_z\dcpl$ & $-4\lso\Delta_z$\\
			\end{tabular}
		\end{ruledtabular}
	\end{table*}
	
	\section{Strain coupling and Kubo formulas}\label{sec:strain}
	
	A homogeneous shear $u_{ij}$ with $\varepsilon_1=u_{xx}=-u_{yy}$ and $\varepsilon_2=u_{xy}$, imposed for example by a surface acoustic wave (Fig.~\ref{fig:schematic}), couples to the Dirac electrons in two ways. The first is geometric: the deformed coordinates send $\mathbf k\to(1-u^T)\mathbf k$~\cite{Bradlyn2012,Shapourian2015}. The second comes from bond-length changes, which produce the elastic gauge field $\mathbf A^{\rm el}_\tau=\tau(\sqrt3\beta/2a_0)(u_{xx}-u_{yy},-2u_{xy})$ of honeycomb crystals~\cite{Cortijo2016,deJuan2012}. Here $\beta=-\partial\ln t/\partial\ln d$ is the dimensionless electron--lattice (Gr\"uneisen) parameter, which measures how strongly the nearest-neighbor hopping $t$ depends on the bond length $d$, with $d=a_0/\sqrt3$ in the unstrained lattice. It is about 2--3 for graphene~\cite{Pereira2009,CastroNeto2009} and is not known for the Hg network of Pt$_2$HgSe$_3$, so we treat it as a parameter. 
	
	The electronic stress operator is $T_{ij}=\partial H/\partial u_{ij}$; its two traceless (shear) components, conjugate to $\varepsilon_1$ and $\varepsilon_2$, are $T_1=\tfrac12(T_{xx}-T_{yy})$ and $T_2=T_{xy}$, i.e., $T_\alpha=\tfrac12\partial H/\partial\varepsilon_\alpha$:
	\begin{subequations}\label{eq:T}
		\begin{align}
			T_1&=-\gamma\,\frac{\hv}{2}(\tau k_x\sigma_x-k_y\sigma_y)+\frac{\sqrt3\beta}{a_0}\frac{\hv}{2}\,\sigma_x,\\
			T_2&=-\gamma\,\frac{\hv}{2}(k_x\sigma_y+\tau k_y\sigma_x)-\frac{\sqrt3\beta}{a_0}\frac{\hv}{2}\,\tau\sigma_y.
		\end{align}
	\end{subequations}The factor $\gamma$ multiplies the $\mathbf k$-linear (geometric) vertex. It equals 1 for the response of the electron fluid to a change of frame, and it is renormalized by hopping modulation for lattice strain~\cite{deJuan2012}. The static Hall viscosity is $\hbar/4$ times the strain-space Berry curvature of the occupied states~\cite{Avron1995,Bradlyn2012}:
	\begin{subequations}\label{eq:kubo}
		\begin{align}
			\eta^c_H&=-2\hbar\,\textstyle\sum'\,\mathcal M^{12}_{nm},\\
			\eta^s_H&=-\hbar\,\textstyle\sum'\big(\mathcal M^{1s,2}_{nm}-\mathcal M^{2s,1}_{nm}\big),\\
			\mathcal M^{ab}_{nm}&=\frac{\mathrm{Im}\big[\langle n|T_a|m\rangle\langle m|T_b|n\rangle\big]}{(E_n-E_m)^2},
		\end{align}
	\end{subequations}
	where $\sum'\equiv\sum_\tau\int d^2k/(2\pi)^2\sum_{n\in\mathrm{occ}}\sum_{m\notin\mathrm{occ}}$ and the label $\alpha s$ denotes $T^s_\alpha =\tfrac12\{T_\alpha,s_z\}$. The spin correlator is antisymmetrized in the strain labels (1$\leftrightarrow$2), not only in operator order. Only this choice is invariant under rotations once $\lambda_R$ mixes spins. For $S_z$-conserving bands it reduces to $\eta_H^s=\sum_{\tau s}s\,\eta_{\tau s}$. Both quantities are given in units of $\hbar/\text{\AA}^2$.
	
	Under $\mathcal T$, $\eta^c_H$ is odd and $\eta_H^s$ is even. Since $\mathcal T$ maps $\dcpl\to-\dcpl$, it follows exactly that $\eta^c_H(-\dcpl)=-\eta^c_H(\dcpl)$ and $\eta^s_H(-\dcpl)=\eta^s_H(\dcpl)$, with $\eta^c_H=0$ at $\dcpl=0$ for any $\lambda_R$.
	
	\section{Results}\label{sec:results}
	
	\subsection{Analytical expressions}\label{sec:analytic}
	
	For $\lambda_R=0$, $\gamma=1$, and $\beta=0$, each flavor gives, at chemical potential $\mu$,
	\begin{subequations}\label{eq:flavor}
		\begin{align}
			\eta_{\tau s}&=\frac{\hbar\,\tau m_{\tau s}}{16\pi(\hv)^2}\,G(m_{\tau s},\mu),\\
			G&=\frac{X^2+2m^2}{\sqrt{X^2+m^2}}-
			\begin{cases}2|m|, & |\mu|\le|m|,\\[2pt] (\mu^2+m^2)/|\mu|, & |\mu|>|m|,\end{cases}
		\end{align}
	\end{subequations}
	with $X\equiv\hv k_c$. Momentum integrals are cut off at $k_c=0.25$~\AA$^{-1}$, about $0.44|\mathbf K_\tau|$ (derivation in Appendix~\ref{app:eta}). Expanding for $|m|\ll X$ at $\mu$ in the gap, and using $\sum_{\tau s}\tau m_{\tau s}=4\dcpl$ and $\sum_{\tau s}s\tau m_{\tau s}=4\lso$, gives
	\begin{subequations}\label{eq:split}
		\begin{align}
			\eta^c_H&=\frac{\hbar k_c}{4\pi\hv}\,\dcpl+\eta_H^{c,\rm univ}+O(m^3/X),\\
			\eta^s_H&=\frac{\hbar k_c}{4\pi\hv}\,\lso+\eta_H^{s,{\rm univ}}+O(m^3/X),\\
			\eta_H^{c,\rm univ}&=-\frac{\hbar}{4\pi}\sum_{\tau s}C_{\tau s}\Big(\frac{m_{\tau s}}{\hv}\Big)^2,\label{eq:univ}\\
			\eta_H^{s,{\rm univ}}&=-\frac{\hbar}{4\pi}\sum_{\tau s}sC_{\tau s}\Big(\frac{m_{\tau s}}{\hv}\Big)^2.\label{eq:univs}
		\end{align}
	\end{subequations}
	The first terms depend on the cutoff, consistent with Refs.~\cite{Hughes2011,Hughes2013}, but they are analytic and independent of $\Delta_z$. The second terms, which carry the non-analytic $m|m|$ dependence, do not depend on the cutoff. Each flavor thus contributes $-C_{\tau s}\hbar/(4\pi\lambda_C^2)$, where $\lambda_C=\hv/|m_{\tau s}|$ is its Compton length. This is the Dirac analog of the ``orbital spin $\times$ density'' form of $\eta^c_H$~\cite{Read2009}.
	
	Table~\ref{tab:univ} lists Eqs.~\eqref{eq:univ} and \eqref{eq:univs} in each phase. The four phases differ in the functional form of $(\eta_H^{c,\rm univ},\eta_H^{s,\rm univ})$, not in which of the two vanishes. Note the exchange $\lso\leftrightarrow\dcpl$ between the QSH and QAH rows.
	
	In the QSH phase, $\sigma_{xy}\equiv0$ and the spin Hall conductivity stays quantized for any $|\dcpl|<\lso-|\Delta_z|$. Yet, to leading order in $|m|/X$, $\eta^c_H=\hbar\dcpl(k_c-4\lso/\hv)/(4\pi\hv)$. It is linear in the Floquet mass, independent of the gate inside the phase, and odd in helicity. In the BI phase $\eta^c_H$ is also linear and odd in $\dcpl$, but its universal part depends on $\Delta_z$. Hall viscosity is therefore a static bulk response that detects light-induced $\mathcal T$ breaking at drive strengths far below the threshold for any change of the dc Hall conductivity. This regime ($|\dcpl|\lesssim10$~meV) is the experimentally accessible one. Other $\mathcal T$-odd quantities, such as the orbital magnetization or the Kerr rotation, are also finite here. In doped samples, the same light also produces an anomalous Hall response~\cite{Yarmohammadi2026AHE}. The Hall viscosity is their mechanical counterpart, with the distinct $m^2$ weighting of Eqs.~\eqref{eq:univ} and \eqref{eq:univs}. The magnitude of the slope depends on the ultraviolet completion, but its existence and its helicity sign do not.
	
	The analytic background has continuous second derivatives. The non-analytic part changes only through $C_{\tau s}$ in Eqs.~\eqref{eq:univ} and \eqref{eq:univs}, at $m_{\tau s}=0$. Defining $\kappa_\Delta\equiv-[2\pi(\hv)^2/\hbar]\,\partial_\Delta^2\eta$, one finds exactly
	\begin{subequations}\label{eq:jumps}
		\begin{align}
			&[\kappa_{\Delta_z}]=[\kappa_{\dcpl}]=\Delta C\quad\text{for }\eta^c_H,\\
			&[\kappa_{\Delta_z}]=[\kappa_{\dcpl}]=\Delta C_s\quad\text{for }\eta^s_H,\\
			&-\tfrac{2\pi(\hv)^2}{\hbar}\big[\partial_{\Delta_z}\partial_{\dcpl}\eta^c_H\big]=\Delta C_v,
		\end{align}
	\end{subequations}
	where $[\cdots]$ is the discontinuity across a phase boundary. The Hessian of $(\eta^c_H,\eta_H^s)$ in the $(\Delta_z,\dcpl)$ plane therefore encodes all three integers. Between boundaries the curvature is not quantized; it carries $O(|m|/X)$ corrections from the background.\begin{figure}[t]
		\centering
		\includegraphics[width=1\linewidth]{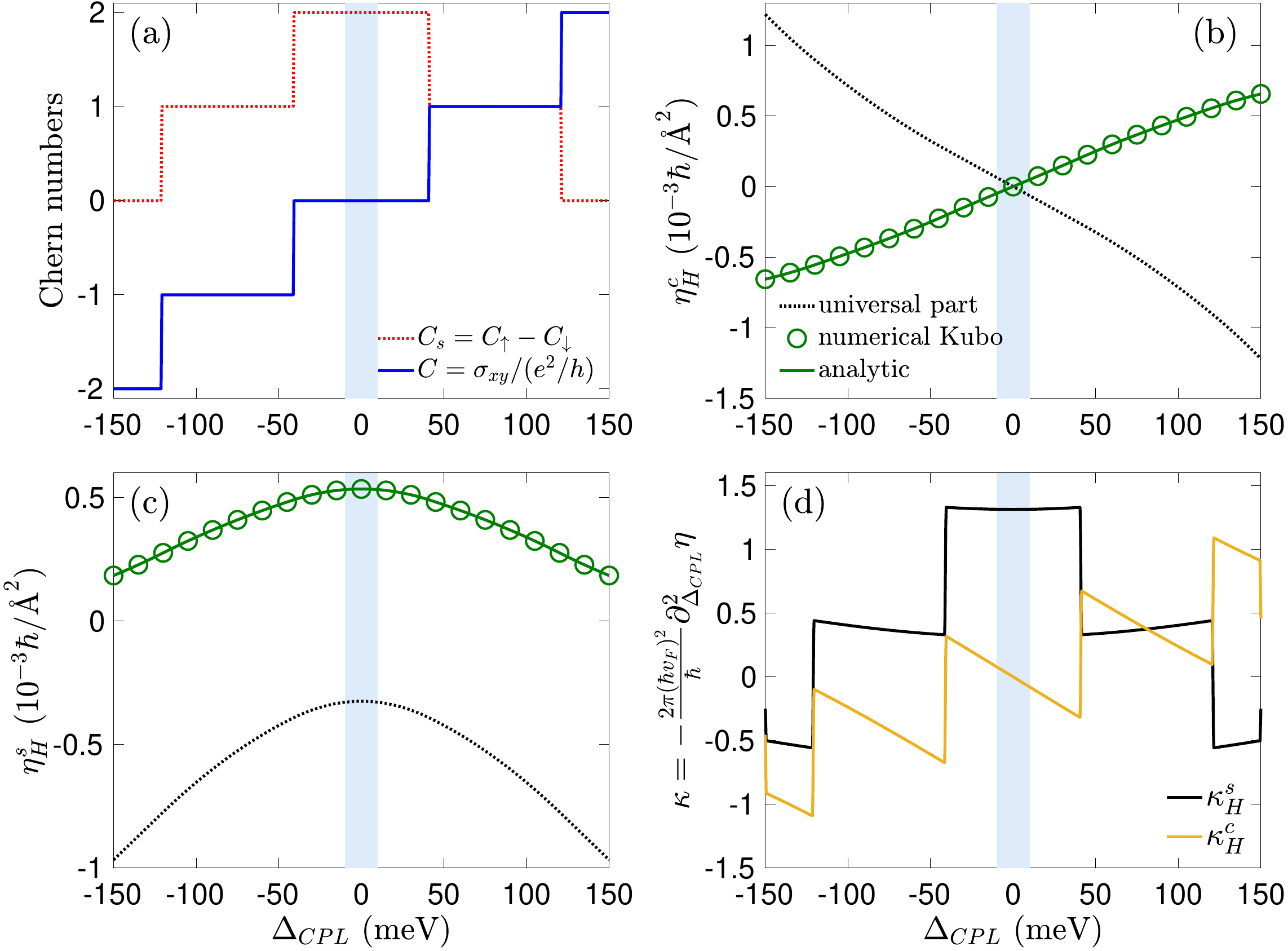}
		\caption{Line cut at $\Delta_z=40$~meV, $\lambda_R=0$, $\mu=0$. (a) $C$ and $C_s$. (b) $\eta^c_H$ and (c) $\eta_H^s$: Eq.~\eqref{eq:flavor} (lines), numerical Kubo evaluation of Eq.~\eqref{eq:kubo} (circles), and the universal parts, Eqs.~\eqref{eq:univ} and \eqref{eq:univs} (dotted). (d) Curvatures $\kappa$ along $\dcpl$; each jump equals the change of $C$ ($\kappa^c_H$) or $C_s$ ($\kappa_H^s$). Light blue region: $|\dcpl|\le10$~meV.}
		\label{fig:linecut}
	\end{figure}
	
	\subsection{Phase diagrams}\label{sec:phases}
	
	Figure~\ref{fig:linecut} shows a cut at fixed gate, $\Delta_z=40$~meV, through three phases: QSH for $|\dcpl|<\lso-\Delta_z=41$~meV, SP-QAH for $41<|\dcpl|<\lso+\Delta_z=121$~meV, and QAH beyond. The trivial BI phase is not reached on this cut. Figure~\ref{fig:linecut}(a) shows the corresponding integers. $C$ is odd in $\dcpl$ and steps $0\to\pm1\to\pm2$. $C_s$ is even and steps $2\to1\to0$, because each transition inverts a single spin-valley cone: first $(\tau,s)=(+,\downarrow)$ [$(-,\uparrow)$ for $\dcpl<0$], then $(-,\downarrow)$ [$(+,\uparrow)$]. These are the integers carried by $\sigma_{xy}$ and the spin Hall conductivity. Inside each phase they are constant, so they carry no information about the size of the drive.
	
	The Hall viscosities behave differently [Figs.~\ref{fig:linecut}(b) and \ref{fig:linecut}(c)]. The numerical Kubo results (circles) agree with Eq.~\eqref{eq:flavor} (lines) over the whole range. $\eta^c_H$ is odd in $\dcpl$, as required by $\mathcal T$, and is finite throughout the QSH window, where $C=0$. Its exact slope at $\dcpl=0$ is $4.9\times10^{-6}\,\hbar/$\AA$^2$ per meV, compared with $3.5\times10^{-6}$ from the leading-order expression of Sec.~\ref{sec:analytic}; the difference comes from the $O(m^3/X)$ terms, since $|m|/X\approx0.2$. For a realistic drive, $|\dcpl|=10$~meV [shaded band], this gives $\eta^c_H\simeq0.05\times10^{-3}\,\hbar/$\AA$^2$, while $\sigma_{xy}$ remains exactly zero. Reversing the helicity reverses $\eta^c_H$. $\eta^s_H$ is even in $\dcpl$. It peaks at $0.53\times10^{-3}\,\hbar/$\AA$^2$ at $\dcpl=0$, where it is set by $\lso$, and decreases smoothly to about $92\%$ of this value at the first transition and $51\%$ at the second.
	
	Neither viscosity jumps at the transitions. This contrasts with the steps in Fig.~\ref{fig:linecut}(a) and contradicts the naive expectation that a topological transition should be visible in every Hall-type response. The reason is the extra factor $k^2$ in the strain vertex, Eq.~\eqref{eq:F12}. It suppresses the band-edge region, so a gap closing changes $\eta$ only through the term $\propto m|m|$ in Eqs.~\eqref{eq:univ} and \eqref{eq:univs}, which is continuous together with its first derivative. The near-linear and near-parabolic shapes come from the cutoff term $\propto k_c$ in Eq.~\eqref{eq:split}. This term is analytic and dominates the magnitude. The universal parts (dotted) are of comparable size but opposite sign. The absolute value of $\eta$ is therefore not universal, but its dependence on gate, light, and doping is.
	
	The transitions, however, do appear in the curvature [Fig.~\ref{fig:linecut}(d)]. Both $\kappa^c_H$ and $\kappa^s_H$ jump exactly at $|\dcpl|=41$ and $121$~meV. The jumps of $\kappa^c_H$ are $+1$ at every boundary, equal to $\Delta C$. The jumps of $\kappa^s_H$ are $+1$ for $\dcpl<0$ and $-1$ for $\dcpl>0$, equal to $\Delta C_s$, as predicted by Eq.~\eqref{eq:jumps}. Between the jumps the curvatures are not quantized. In the QSH window, for example, $\kappa^s_H\simeq1.3$ instead of $C_s=2$, and $\kappa^c_H$ varies linearly through zero instead of staying at $C=0$. These offsets come from the $O(m^3/X)$ terms of the background, which are analytic, so they shift the plateaus but leave the jumps unchanged. Only the discontinuities are universal and topological. The ``helicity fingerprint'' is thus twofold: $\eta^c_H$ and $\kappa^c_H$ are odd under $\dcpl\to-\dcpl$, while $\eta^s_H$ and $\kappa^s_H$ are even.	\begin{figure}[t]
		\centering
		\includegraphics[width=0.9\linewidth]{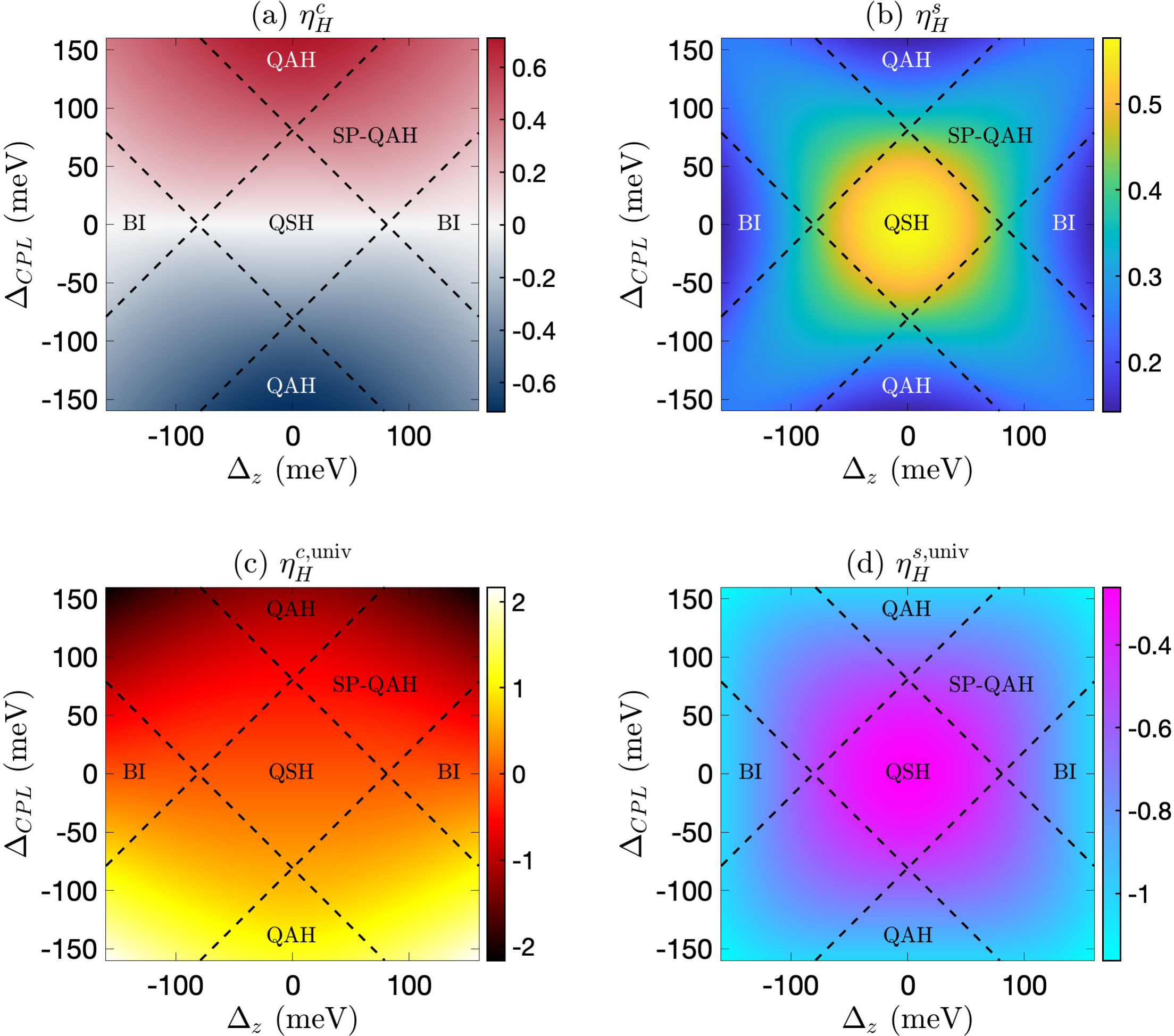}
		\caption{Hall viscosities in the $(\Delta_z,\dcpl)$ plane at $\mu=0$ and $\lambda_R=0$, in units of $10^{-3}\,\hbar/$\AA$^2$. (a) $\eta^c_H$ and (b) $\eta^s_H$ from Eq.~\eqref{eq:flavor}. (c) $\eta^{c,\rm univ}_H$ and (d) $\eta^{s,\rm univ}_H$, the cutoff-independent parts [Eqs.~\eqref{eq:univ} and \eqref{eq:univs}]. Dashed lines: phase boundaries $|\Delta_z\pm\dcpl|=\lso$. These enclose the QSH diamond and the QAH (top and bottom) and BI (left and right) wedges; the four remaining sectors are SP-QAH (one is labeled). $\eta^c_H$ is odd and $\eta^s_H$ even in $\dcpl$; both are even in $\Delta_z$.}
		\label{fig:maps}
	\end{figure}
	
	Figure~\ref{fig:maps} extends the line cut to the full $(\Delta_z,\dcpl)$ plane. The total viscosities [Figs.~\ref{fig:maps}(a) and \ref{fig:maps}(b)] are smooth across all boundaries. The sign of $\eta^c_H$ is set entirely by the helicity, and it vanishes only on the line $\dcpl=0$, in agreement with $\mathcal T$ symmetry. It is finite in the QSH and BI phases, where $\sigma_{xy}=0$. The pattern is dominated by the gate-independent background $\hbar k_c\dcpl/4\pi\hv$ of Eq.~\eqref{eq:split}, which produces the nearly horizontal contours. $\eta^s_H$ is largest at the center of the QSH diamond, where it is set by $\lso$. It decreases monotonically toward the QAH and BI wedges at the corners of the map. Neither map shows the phase boundaries directly.
	
	The cutoff-independent parts [Figs.~\ref{fig:maps}(c) and \ref{fig:maps}(d)] do show them. They change functional form at every dashed line, in the way listed in Tab.~\ref{tab:univ}. Inside the QSH diamond, $\eta^{c,\rm univ}_H\propto-\lso\dcpl$ does not depend on $\Delta_z$, so its contours are horizontal, and $\eta^{s,\rm univ}_H\propto-(\lso^2+\Delta_z^2+\dcpl^2)$ has circular contours centered at the origin. In the QAH wedges the roles of the two viscosities exchange: $\eta^{s,\rm univ}_H\propto-\lso|\dcpl|$ is gate independent, and $\eta^{c,\rm univ}_H$ takes the circular form. In the BI wedges both depend linearly on the gate, $\eta^{c,\rm univ}_H\propto-|\Delta_z|\dcpl$ and $\eta^{s,\rm univ}_H\propto-\lso|\Delta_z|$. This produces vertical contours in Fig.~\ref{fig:maps}(d). The SP-QAH sectors interpolate between these limits. Because each phase has its own dependence on $(\Delta_z,\dcpl)$, the phase is identified by how the viscosity responds to gate and light, not by its value at a single point.
	
	This criterion is accessible experimentally. The background term in Eq.~\eqref{eq:split} is independent of $\Delta_z$, so a gate sweep at fixed helicity measures $\partial_{\Delta_z}\eta^c_H=\partial_{\Delta_z}\eta^{c,\rm univ}_H$ up to $O(m^2/X)$. This derivative vanishes throughout the QSH phase and becomes finite at its boundary, where it starts linearly. The same holds for $\eta^s_H$ under a helicity-even light-intensity sweep inside the QAH phase. In both cases the second derivatives jump by the integers of Eq.~\eqref{eq:jumps}, as shown along one cut in Fig.~\ref{fig:linecut}(d). The universal parts are comparable to, or larger than, the total viscosities, because they partially cancel the background.
	
	\subsection{Rashba coupling}\label{sec:rashba}
	
	Figure~\ref{fig:rashba} shows the spin Hall viscosity when $S_z$ is not conserved. Without light, gating drives the QSH--BI transition. For $\lambda_R=0$ this happens at $\Delta_z=\lso$, where the cones $(\tau,s)=(+,\downarrow)$ and $(-,\uparrow)$ close simultaneously. Rashba coupling moves the transition to lower gate fields, $\Delta_z^c=\lso-\lambda_R^2/\lso$ [Eq.~\eqref{eq:dzc}]. It also shifts the gap center away from zero energy, which is why the filling is fixed at two bands. The viscosity itself [Fig.~\ref{fig:rashba}(a)] changes only weakly. Spin mixing reduces $\eta^s_H$ by about $4\%$ at $\Delta_z=0$ for $\lambda_R=60$~meV and slightly more near the transition. Every curve decreases smoothly with $\Delta_z$, with no visible feature at $\Delta_z^c$, as in the $S_z$-conserving case. At the level of $\eta^s_H$ itself, Rashba coupling therefore neither destroys the response nor creates a step.\begin{figure}[t]
		\centering
		\includegraphics[width=\columnwidth]{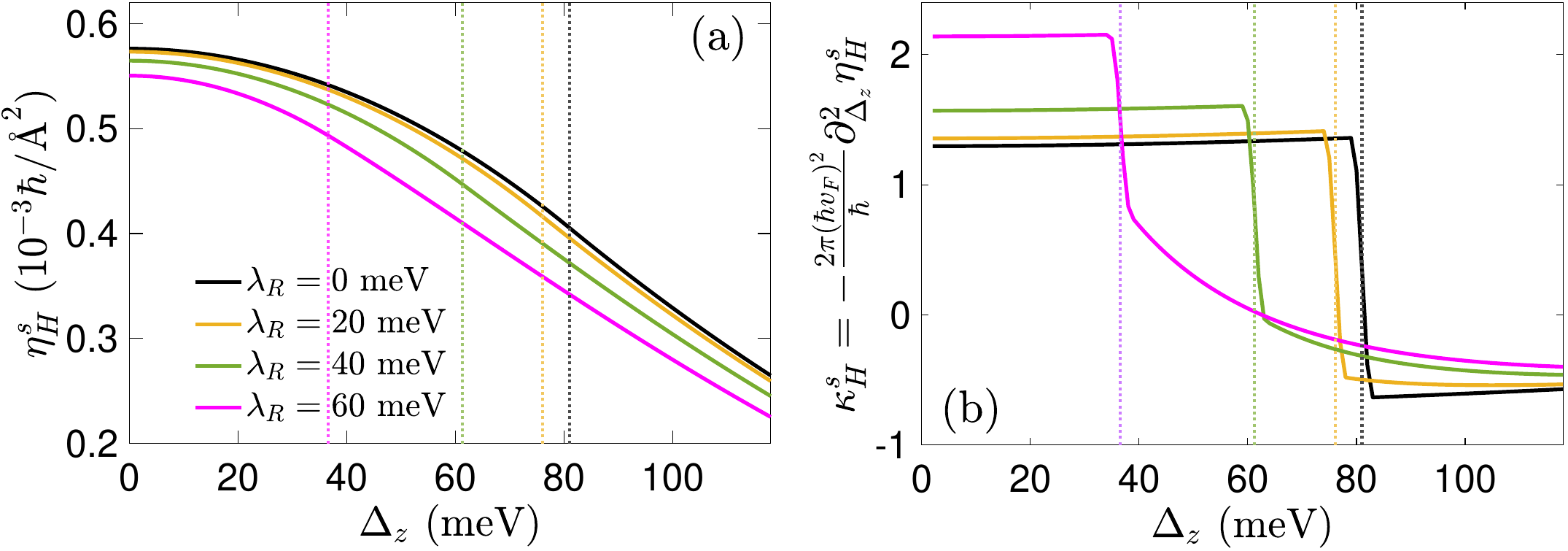}
		\caption{Spin Hall viscosity with $S_z$-breaking Rashba coupling at $\dcpl=0$ and half filling. (a) $\eta^s_H$ versus $\Delta_z$ for $\lambda_R=0$, 20, 40, and 60~meV, from Eq.~\eqref{eq:kubo}. (b) Its curvature along the gate, $\kappa^s_H=-[2\pi(\hv)^2/\hbar]\,\partial^2_{\Delta_z}\eta^s_H$. Dotted lines: QSH--BI boundary $\Delta_z^c(\lambda_R)$ of Eq.~\eqref{eq:dzc}. The curvature jumps exactly at $\Delta_z^c$. For $\lambda_R=0$ the jump equals $\Delta C_s=-2$; it shrinks as $\lambda_R$ grows.}
		\label{fig:rashba}
	\end{figure}\begin{figure*}[t]
	\centering
	\includegraphics[width=0.75\linewidth]{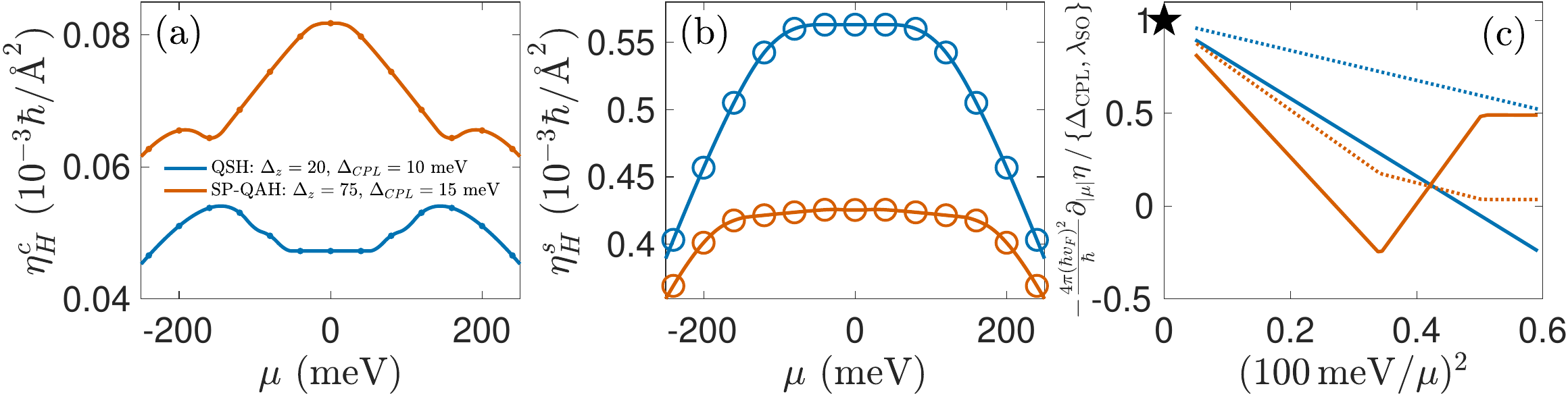}
	\caption{Doping dependence of the Hall viscosities at a QSH point ($\Delta_z=20$, $\dcpl=10$~meV, blue) and an SP-QAH point ($\Delta_z=75$, $\dcpl=15$~meV, orange). Both are reachable with weak light. (a) $\eta^c_H(\mu)$ and (b) $\eta^s_H(\mu)$; lines: Eq.~\eqref{eq:flavor}, circles in (b): numerical Kubo evaluation of Eq.~\eqref{eq:kubo}. Flat regions mark the bulk gap; kinks occur at the band edges $|\mu|=|m_{\tau s}|$. (c) Normalized gate slopes, Eq.~\eqref{eq:slope}, versus $(100~\mathrm{meV}/\mu)^2$: $\eta^c_H$ divided by $\dcpl$ (solid) and $\eta^s_H$ divided by $\lso$ (dotted). Once all four bands are doped, the curves are straight lines that extrapolate to 1 (star).}
	\label{fig:doping}
	\end{figure*}
	
	The curvature [Fig.~\ref{fig:rashba}(b)], however, separates the two phases sharply. For every $\lambda_R$, $\kappa^s_H$ jumps exactly at $\Delta_z^c(\lambda_R)$. Equation~\eqref{eq:kubo} thus locates the $\mathbb Z_2$ transition without any spin-projection scheme. The size of the jump, however, is no longer quantized. It equals $\Delta C_s=-2$ for $\lambda_R=0$ and decreases to about $-1.9$, $-1.6$, and $-1.35$ for $\lambda_R=20$, 40, and 60~meV. The reason is that one of the two states that invert at $\mathbf k=0$ is a Rashba mixture $u|A\!\downarrow\rangle+w|B\!\uparrow\rangle$ rather than a pure spin state. Its spin weight, its effective velocity, and the rate at which its mass changes with $\Delta_z$ all deviate from the Dirac values. The non-analytic term $\propto m|m|$ survives, but its coefficient is no longer an integer. Away from the transition, the QSH-side curvature grows with $\lambda_R$. On the BI side it relaxes toward the $\lambda_R=0$ curve, slowly for large $\lambda_R$. Both effects come from the analytic background. In short, for realistic Rashba coupling the spin Hall viscosity is a sharp but non-quantized marker of the topological transition. This differs from the spin Chern number, which needs a projection scheme to be defined for $\lambda_R\neq0$.
	
	\subsection{Doped regime}\label{sec:doping}
	
	In exfoliated or gated samples the chemical potential is rarely at charge neutrality. Figure~\ref{fig:doping} therefore follows both viscosities through the bands. For $|\mu|$ inside the gap they are pinned to their insulating values. This gives the flat regions in Figs.~\ref{fig:doping}(a) and \ref{fig:doping}(b), which extend to $|\mu|=51$~meV at the QSH point but only to $9$~meV at the SP-QAH point, whose gap is nearly closed. Once $|\mu|$ crosses a band edge $|m_{\tau s}|$, Pauli blocking removes the interband weight of that flavor for $k<k_F$ [Appendix~\ref{app:eta}]. This produces a kink at each of the four edges: $51$, $71$, $91$, and $111$~meV (QSH), and $9$, $21$, $141$, and $171$~meV (SP-QAH). $\eta^c_H$ responds nonmonotonically, because the blocked flavors contribute with opposite signs $\tau m_{\tau s}$. At the QSH point it rises near $|\mu|\approx150$~meV before decreasing. At the SP-QAH point it falls from its gap value. $\eta^s_H$ decreases monotonically, by about $30\%$ at $|\mu|=250$~meV for the QSH point. The responses remain finite and gate tunable throughout. Both are even in $\mu$ because Eq.~\eqref{eq:H} is particle-hole symmetric for $\lambda_R=0$.
	
	The magnitudes depend on the cutoff, but their derivatives with respect to the chemical potential do not. For $|\mu|>|m_{\tau s}|$, Eq.~\eqref{eq:flavor} gives $\partial\eta_{\tau s}/\partial|\mu|=-\hbar\tau m_{\tau s}(1-m_{\tau s}^2/\mu^2)/[16\pi(\hv)^2]$, which does not involve $X$. Summing over flavors with $\sum_{\tau s}\tau m_{\tau s}=4\dcpl$ gives
	\begin{equation}
		-\frac{4\pi(\hv)^2}{\hbar}\frac{\partial\eta^c_H}{\partial|\mu|}=\dcpl-\frac{1}{4\mu^2}\sum_{\tau s}\tau m_{\tau s}^3,
		\label{eq:slope}
	\end{equation}
	once $|\mu|$ exceeds all $|m_{\tau s}|$. Replacing $\tau\to s\tau$ and $\dcpl\to\lso$ gives the result for $\eta^s_H$. Equation~\eqref{eq:slope} contains no cutoff. Plotted against $\mu^{-2}$, the gate slope of $\eta^c_H$ is therefore a straight line that extrapolates to $\dcpl$, and that of $\eta^s_H$ one that extrapolates to $\lso$ [Fig.~\ref{fig:doping}(c)]. For the QSH point all bands are doped over the whole range shown, and both curves follow this law. For the SP-QAH point, the straight-line region starts only beyond the highest edge, $|\mu|>171$~meV [$(100/\mu)^2<0.34$]. The kink at $0.34$ and the plateau beyond $0.5$ ($|\mu|<141$~meV) mark the two remote bands entering. In this regime a gate sweep measures the light-induced Haldane mass directly, independent of the ultraviolet completion. This is a Hall-viscous analog of a St\v{r}eda relation~\cite{Hidaka2013}. We keep only the intrinsic, Fermi-sea contribution. In the metallic regime, extrinsic (disorder) and hydrodynamic (collision-dominated) contributions to the stress response~\cite{Berdyugin2019}, and photocarrier occupations~\cite{Sato2019}, need a separate treatment. Drives beyond the monochromatic high-frequency limit, such as two-color or chirped fields, give additional control~\cite{Yarmohammadi2026TwoColor,d2c4-rp5k} but are not considered here.
	
	\subsection{Lattice versus fluid Hall viscosity}\label{sec:lattice}
	
	The geometric vertex ($\gamma$) and the elastic-gauge vertex ($\beta$) in Eq.~\eqref{eq:T} do not interfere for isotropic cones: the cross terms are odd in $\mathbf k$ and vanish after angular integration. Hence
	\begin{subequations}\label{eq:latt}
		\begin{align}
			\eta_H^{c,\rm latt}&=\gamma^2\eta^c_H+\eta_H^{c,e},\qquad \eta_H^{s,\rm latt}=\gamma^2\eta^s_H+\eta_H^{s,e},\\
			\eta_H^{c,e}&\simeq-\frac{3\hbar\beta^2}{8\pi a_0^2}\,C,\qquad\quad \eta_H^{s,e}\simeq-\frac{3\hbar\beta^2}{8\pi a_0^2}\,C_s,
		\end{align}
	\end{subequations}
	up to corrections of order $|m_{\tau s}|/X$ from the continuum cutoff. The elastic-gauge part is the Hall-viscosity counterpart of $\sigma_{xy}$~\cite{Cortijo2016,Selch2026}: it is quantized and steplike. It dominates the phonon Hall viscosity that a surface-acoustic-wave experiment measures~\cite{Barkeshli2012}. Slow lattice deformations likewise control other spin responses of Rashba systems~\cite{Yarmohammadi2026Phonon}.
	
	Figure~\ref{fig:lattice} illustrates this near the gate-driven transition, at $\Delta_z=75$~meV. There, a Floquet mass of only $|\dcpl|=6$~meV, within the realistic range of Sec.~\ref{sec:model}, closes one cone and drives QSH$\to$SP-QAH. For $\beta=0$, only the geometric part contributes. It is small, smooth, and odd in $\dcpl$, as in Fig.~\ref{fig:linecut}. A finite $\beta$ changes the picture qualitatively. In the QSH window $C=0$, so $\eta^{c,\rm latt}_H$ reduces to the geometric term. In the SP-QAH sectors it jumps for $\beta=2$ and $\dcpl\gtrless0$. This is about 150 times the geometric value at the same drive. Its sign follows the helicity, so reversing $\xi$ switches the phonon Hall viscosity between two plateaus of opposite sign. The spin part is helicity-even. It is most negative in the QSH window ($C_s=2$) and rises by about half in the SP-QAH sectors ($C_s=1$).
	
	The step heights scale as $\beta^2$ and agree with $3\hbar\beta^2/8\pi a_0^2$ per unit change of $C$ within the cutoff correction. This correction is about 5\% for the charge steps, which involve the light cones ($|m|=9$ and $21$~meV), and about 35\% for the spin plateaus, which also contain the heavy cones ($|m|=141$ and $171$~meV). The small tilt of each plateau is the geometric term $\gamma^2\eta^c_H$. Two conclusions follow. First, a phonon-based probe sees mainly the topology: helicity-odd steps $\propto\beta^2\Delta C$. The geometric part, which carries the mass information of Eqs.~\eqref{eq:univ} and \eqref{eq:univs}, controls the electron-fluid response. Second, the two can be separated. Within a fixed phase $\eta^{c,e}_H$ is constant, so the $\Delta_z$ and $\mu$ dependences in Figs.~\ref{fig:maps} and \ref{fig:doping} come entirely from $\gamma^2\eta^c_H$. We note that the exact value of $\beta$ for the Hg network—where hopping is mediated by Pt and Se orbitals—is unknown and requires an \emph{ab initio} calculation, which lies beyond the scope of this work.\begin{figure}[t]
		\centering
		\includegraphics[width=\columnwidth]{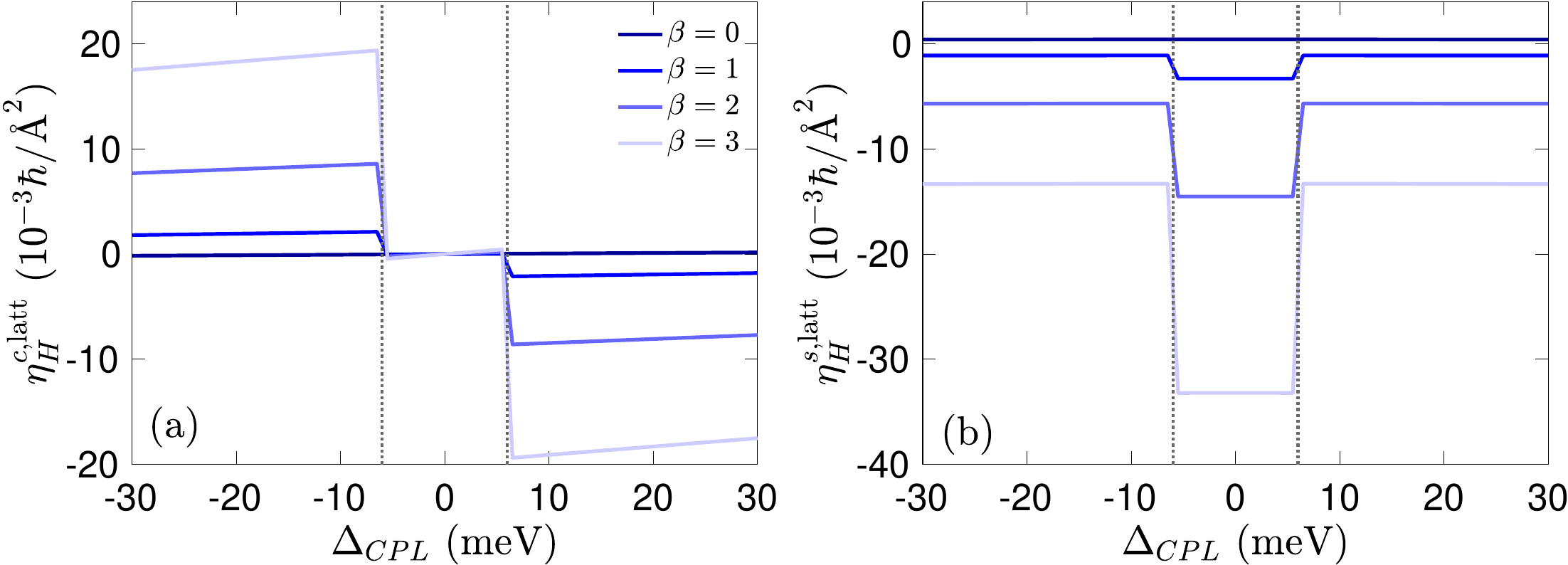}
		\caption{Lattice (phonon) Hall viscosities, Eq.~\eqref{eq:latt}, versus $\dcpl$ at fixed gate, $\Delta_z=75$~meV, with $\gamma=1$, $\mu$ in the gap, and $\lambda_R=0$. (a) Charge and (b) spin components for hopping--strain couplings $\beta=0$ (geometric part only), 1, 2, and 3. Dotted lines: $|\dcpl|=\lso-\Delta_z=6$~meV, where weak light switches the system from QSH ($C=0$, $C_s=2$) to SP-QAH ($C=\pm1$, $C_s=1$). The steps come from the elastic-gauge-field term and scale as $\beta^2\Delta C$ and $\beta^2\Delta C_s$.}
		\label{fig:lattice}
	\end{figure}

	\section{Discussion and conclusions}\label{sec:conclusions}
	
	The results hold for any buckled Kane--Mele material, but the materials favor different measurements. The cutoff-independent parts scale as $(m_{\tau s}/\hv)^2\sim(\lso/\hv)^2$. With the parameters of Ref.~\cite{LiuJiangYao2011}, this factor is about 8 times smaller in germanene, 19 times smaller in stanene and 1000 times smaller in silicene than in \Pt. A small $\lso$, on the other hand, places the transitions within reach of weak drives: in silicene ($\lso\approx4$~meV) Floquet masses of a few meV already cross the whole phase diagram, so all curvature jumps of Eq.~(\ref{eq:jumps}) become accessible, although at temperatures well below $\lso/k_B\approx45$~K. The elastic-gauge steps of Eq.~(\ref{eq:latt}) do not depend on $\lso$ and scale as $\beta^2/a_0^2$. For equal $\beta$ they are 2.5 to 3.6 times larger in the Xenes, whose lattice constants are shorter ($a_0=3.86$, 4.02 and 4.70~\AA\ for silicene, germanene and stanene~\cite{LiuJiangYao2011}, compared with 7.35~\AA\ for Pt$_2$HgSe$_3$~\cite{Vymazalova2012}). \Pt\ therefore gives the largest mass-resolved (fluid) signal and the most robust QSH phase, while silicene is best suited to mapping the complete sequence of light-induced transitions.
	
	Three experimental routes follow from these results. (i) In a gated Hall bar, gate sweeps at fixed helicity, together with the doping slope of Eq.~\eqref{eq:slope}, give access to the cutoff-independent geometric viscosity. Because the relation of Ref.~\cite{Hoyos2012} assumes Galilean invariance, a Dirac-specific link to the nonlocal Hall response~\cite{Sherafati2016} is needed to read $\eta^c_H$ from transport. (ii) Surface acoustic waves on a piezoelectric substrate measure $\eta_H^{c,\rm latt}$, whose dominant $\beta^2C$ steps can be switched by light near the gate-tuned transition. (iii) Reversing the helicity reverses $\eta^c_H$ and leaves $\eta^s_H$ unchanged, which isolates the light-induced part. Trigonal warping and the lattice produce additional anisotropic components~\cite{Rao2020}, and interactions, disorder, and Floquet heating~\cite{Sato2019} will affect the quantitative values. Equations~\eqref{eq:univ}, \eqref{eq:jumps}, and \eqref{eq:slope} do not depend on the ultraviolet completion of the Dirac model; interaction and disorder corrections to them are beyond the scope of this work.
	
	In summary, the Hall viscosities of light-driven Pt$_2$HgSe$_3$ are not piecewise-constant topological invariants. Their cutoff-independent part weights each Chern number by the squared Dirac mass. This makes charge hall viscosity a static probe of weak, helicity-controlled $\mathcal T$ breaking inside the QSH phase, where charge Hall conductivity vanishes. For spin-conserving bands the topological transitions appear as quantized jumps of the viscosity curvatures; with Rashba coupling the jumps persist but are no longer quantized. The doping slope gives the Floquet and spin-orbit masses directly. Separating the geometric and elastic-gauge contributions tells which of these features each measurement accesses.
	
	\begin{acknowledgments}
		
	\end{acknowledgments}
	
	\appendix
	
	\section{Derivation of the effective Hamiltonian}\label{app:H}
	
	\subsection{Lattice model}
	
	The low-energy bands of monolayer Pt$_2$HgSe$_3$ are captured by a Kane--Mele model on the buckled Hg honeycomb lattice~\cite{Marrazzo2018,Kane2005a,Kane2005b}:
	\begin{align}
		H_{\rm KM}&=-t\sum_{\langle ij\rangle}c_i^\dagger c_j+\frac{i\lso}{3\sqrt3}\sum_{\langle\langle ij\rangle\rangle}\nu_{ij}\,c_i^\dagger s_z c_j\notag\\
		&\quad+i\lambda_R^{\rm latt}\sum_{\langle ij\rangle}c_i^\dagger(\mathbf s\times\hat{\mathbf d}_{ij})_z c_j+\Delta_z\sum_i\zeta_i\,c_i^\dagger c_i .\label{eq:KM}
	\end{align}
	Here $\nu_{ij}=\pm1$ is the chirality of the second-neighbor path, $\hat{\mathbf d}_{ij}$ is the in-plane unit vector of the nearest-neighbor bond (length $a_0/\sqrt3$), $\zeta_i=\pm1$ on sublattice $A/B$, and $\Delta_z=eE_zd$ with $d$ the vertical Hg buckling. Expanding around $\mathbf K_\tau$ to first order in $\mathbf k a_0$ gives the static part of Eq.~\eqref{eq:H}, with $\hv=\sqrt3ta_0/2$, $\lambda_R=3\lambda_R^{\rm latt}/2$, and gauge phases absorbed into the basis. The Rashba term arises from nearest-neighbor spin-flip hopping, so its leading term at $\mathbf K_\tau$ does not depend on $\mathbf k$:
	\begin{subequations}\label{eq:Rv}
		\begin{align}
			H_R&=\lambda_R(\tau\sigma_x s_y-\sigma_y s_x)=\frac{\lambda_R}{v_F}(\mathbf v\times\mathbf s)_z,\\
			\mathbf v&=\partial_{\hbar\mathbf k}H_\tau=v_F(\tau\sigma_x,\sigma_y).
		\end{align}
	\end{subequations}
	For a parabolic band, $\mathbf v=\hbar\mathbf k/m$ and Eq.~\eqref{eq:Rv} reduces to the Bychkov--Rashba form $\alpha(k_xs_y-k_ys_x)$. In a Dirac system the sublattice pseudospin plays the role of the velocity. A $\mathbf k$-linear ``intrinsic'' Rashba term $\propto\tau\sigma_z(k_xs_y-k_ys_x)$ also exists in buckled lattices~\cite{LiuJiangYao2011}. It comes from second-neighbor hopping, vanishes at $\mathbf K_\tau$, and is neglected here.
	
	\subsection{Floquet Hamiltonian}
	
	Minimal coupling $\hbar\mathbf k\to\hbar\mathbf k+e\mathbf A(t)$ acts only on the $\mathbf k$-dependent kinetic term. The mass terms $\lso$, $\Delta_z$, and $\lambda_R$ do not depend on $\mathbf k$ and therefore stay static. Hence $H_\tau(t)=H_0+H_{+1}e^{i\Omega t}+H_{-1}e^{-i\Omega t}$ with
	\begin{equation}
		H_{\pm1}=\frac{eA_0v_F}{2}\,(\tau\sigma_x\mp i\xi\sigma_y).
		\label{eq:Hpm}
	\end{equation}
	The high-frequency (van Vleck) expansion~\cite{Bukov2015} gives
	\begin{subequations}\label{eq:vV}
		\begin{align}
			H_{\rm eff}&=H_0+\frac{[H_{+1},H_{-1}]}{\hbar\Omega}+O\!\left(\frac{(eA_0v_F)^2\,\epsilon}{(\hbar\Omega)^2}\right),\\
			[H_{+1},H_{-1}]&=-\xi\tau\,(eA_0v_F)^2\,\sigma_z,
		\end{align}
	\end{subequations}
	where $\epsilon\in\{\lso,|\Delta_z|,\lambda_R,\hv k\}$. Thus $H_{\rm eff}=H_0+\tau\dcpl\sigma_z$ with $\dcpl$ given by Eq.~\eqref{eq:Hc}. Because $H_{\pm1}$ contain no spin operator, the first-order term generates no spin structure: the Rashba coupling is not modified at $O(1/\Omega)$. All static couplings enter only the $O(\Omega^{-2})$ terms. These are suppressed by $\epsilon/\hbar\Omega$ relative to $\dcpl$, or by $|\dcpl|/\hbar\Omega\approx1\%$ relative to the static term they correct, and we drop them.
	
	\subsection{Lattice corrections}
	
	On the lattice, the Peierls phase $e^{ie\mathbf A\cdot\mathbf d_{ij}/\hbar}$ also dresses the Rashba and intrinsic spin-orbit hoppings. This has two effects. (i) It renormalizes them by $J_0(eA_0a_0/\sqrt3\hbar)\simeq1-(eA_0a_0)^2/12\hbar^2$. For $|\dcpl|=10$~meV and $\hbar\Omega=1.5$~eV, $eA_0a_0/\sqrt3\hbar=\sqrt{|\dcpl|\hbar\Omega}\,a_0/(\sqrt3\hv)\simeq0.26$, so the correction is about 2\%. (ii) It generates spin-mixing cross terms between the kinetic and Rashba harmonics of relative size $\lambda_Ra_0/(\sqrt3\hv)$ compared with $\dcpl$, i.e., about $8\%$ for $\lambda_R=40$~meV. These corrections are irrelevant for the results presented here: the Floquet mass is used only with $\lambda_R=0$, and Rashba coupling only with $\dcpl=0$.
	
	\section{Chern number of a single Dirac flavor}\label{app:C}
	
	For $\lambda_R=0$, each block of Eq.~\eqref{eq:H} reads $H_{\tau s}=\mathbf h\cdot\boldsymbol\sigma$ with
	\begin{subequations}\label{eq:dvec}
		\begin{align}
			\mathbf h&=(\tau\hv k_x,\ \hv k_y,\ m_{\tau s})\notag \\ &=E\,(\sin\theta\cos\phi,\ \sin\theta\sin\phi,\ \cos\theta),\\
			E&=\sqrt{(\hv k)^2+m_{\tau s}^2},\quad \cos\theta=\frac{m_{\tau s}}{E},\quad \sin\theta=\frac{\hv k}{E},
		\end{align}
	\end{subequations}
	where $\phi=\phi_{\mathbf k}$ for $\tau=+1$ and $\phi=\pi-\phi_{\mathbf k}$ for $\tau=-1$, with $\phi_{\mathbf k}=\arg(k_x+ik_y)$. Hence $\nabla_{\mathbf k}\phi=\tau\nabla_{\mathbf k}\phi_{\mathbf k}=\tau\hat{\boldsymbol\phi}/k$: the two valleys have opposite winding. The occupied (lower) eigenstate is
	\begin{equation}
		|u_-\rangle=\big(\sin\tfrac{\theta}{2},\ -e^{i\phi}\cos\tfrac{\theta}{2}\big)^T .
		\label{eq:uminus}
	\end{equation}
	Its Berry connection and curvature, with the convention $\Omega_{xy}=\partial_{k_x}\mathcal A_y-\partial_{k_y}\mathcal A_x=-2\,\mathrm{Im}\langle\partial_{k_x}u_-|\partial_{k_y}u_-\rangle$, are
	\begin{subequations}\label{eq:berry}
		\begin{align}
			\boldsymbol{\mathcal A}&=i\langle u_-|\nabla_{\mathbf k}u_-\rangle=-\cos^2\!\tfrac{\theta}{2}\,\nabla_{\mathbf k}\phi,\\
			\Omega_{xy}&=\big[\nabla_{\mathbf k}\times\boldsymbol{\mathcal A}\big]_z=\tfrac{1}{2}\sin\theta\,\big(\partial_k\theta\big)\,\frac{\tau}{k},\\
			\partial_k\theta&=\frac{\hv\,m_{\tau s}}{E^2}
			\ \Rightarrow\
			\Omega_{xy}=\frac{\tau\,m_{\tau s}(\hv)^2}{2E^3}.
		\end{align}
	\end{subequations}
	Equivalently, $\Omega_{xy}=\tfrac12\hat{\mathbf h}\cdot(\partial_{k_x}\hat{\mathbf h}\times\partial_{k_y}\hat{\mathbf h})$. Integrating over the valley gives
	\begin{subequations}\label{eq:Cint}
		\begin{align}
			&C_{\tau s}=\frac{1}{2\pi}\int d^2k\,\Omega_{xy}
			=\frac{\tau m_{\tau s}}{2}\int_0^{k_c}\!\frac{(\hv)^2\,k\,dk}{\big[(\hv k)^2+m_{\tau s}^2\big]^{3/2}}\\
			&=\frac{\tau}{2}\,\mathrm{sgn}\,m_{\tau s}\Big(1-\frac{|m_{\tau s}|}{\sqrt{X^2+m_{\tau s}^2}}\Big)
			\ \xrightarrow{X\gg|m|}\ \frac{\tau}{2}\,\mathrm{sgn}\,m_{\tau s}.
		\end{align}
	\end{subequations}
	Geometrically, $\hat{\mathbf h}$ sweeps one hemisphere (solid angle $2\pi$). The pole it starts from is fixed by $\mathrm{sgn}\,m_{\tau s}$, and the sense of winding by $\tau$, which gives $\pm1/2$. The half-integer value is a property of a single continuum Dirac cone. In the full Brillouin zone only sums over flavors carry physical meaning, and these are integers: the total $C=\sum_{\tau s}C_{\tau s}$, the spin $C_s=\sum_{\tau s}sC_{\tau s}$, and the valley $C_v=\sum_{\tau s}\tau C_{\tau s}$. They give $\sigma_{xy}=Ce^2/h$ and the quantized spin Hall response for $S_z$-conserving bands. The overall sign of $\sigma_{xy}$ depends on the sign convention for the electron charge. The $O(|m|/X)$ cutoff correction in Eq.~\eqref{eq:Cint} does not affect these integers. It is the same correction that appears in the elastic-gauge term of Eq.~\eqref{eq:latt}.
	
	\section{Hall viscosity of a single Dirac flavor}\label{app:eta}
	
	For an isotropic odd viscosity, $\langle T_{xx}-T_{yy}\rangle=4\eta^c_H\dot\varepsilon_2$ and $2\langle T_{xy}\rangle=-4\eta^c_H\dot\varepsilon_1$ per unit area~\cite{Avron1995}. The adiabatic response to the strain parameters is $\hbar F_{12}$, where $F_{12}=-2\,\mathrm{Im}\sum_{m\ne n}\langle n|\partial_{\varepsilon_1}H|m\rangle\langle m|\partial_{\varepsilon_2}H|n\rangle/(E_n-E_m)^2$ is the strain-space Berry curvature of the occupied states. Hence $\eta^c_H=(\hbar/4)\int d^2k\,F_{12}/(2\pi)^2$. Since $\partial_{\varepsilon_\alpha}H=2T_\alpha$, this is Eq.~\eqref{eq:kubo}.
	
	For $\lambda_R=0$, $\gamma=1$, and $\beta=0$, each block is $H=\mathbf h\cdot\boldsymbol\sigma$ with $\mathbf h$ given in Eq.~\eqref{eq:dvec}. The strain vertices are
	\begin{subequations}\label{eq:ab}
		\begin{align}
			\partial_{\varepsilon_1}H&=\mathbf a\cdot\boldsymbol\sigma,\qquad \mathbf a=-\hv\,(\tau k_x,\,-k_y,\,0),\\
			\partial_{\varepsilon_2}H&=\mathbf b\cdot\boldsymbol\sigma,\qquad \mathbf b=-\hv\,(\tau k_y,\,k_x,\,0),\\
			\mathbf a\times\mathbf b&=\tau(\hv)^2k^2\,\hat{\mathbf z}.
		\end{align}
	\end{subequations}
	The two-band result $\Omega=\mathbf h\cdot(\partial\mathbf h\times\partial\mathbf h)/2E^3$ of Appendix~\ref{app:C} applies with the $k$ derivatives replaced by $\mathbf a$ and $\mathbf b$. The lower band therefore has
	\begin{equation}
		F_{12}(\mathbf k)=\frac{\mathbf h\cdot(\mathbf a\times\mathbf b)}{2E^3}=\frac{\tau m(\hv)^2k^2}{2E^3}.
		\label{eq:F12}
	\end{equation}
	A pair of states contributes only when one is occupied and the other empty. For $|\mu|\le|m|$ this holds for all $0<k<k_c$. For $|\mu|>|m|$, Pauli blocking removes $k<k_F$, where $E(k_F)=|\mu|$. With $x=\hv k$ and $X=\hv k_c$,
	\begin{subequations}\label{eq:etaint}
		\begin{align}
			&\eta_{\tau s}=\frac{\hbar}{4}\int_{k_0}^{k_c}\!\frac{k\,dk}{2\pi}\,F_{12}=\frac{\hbar\,\tau m}{16\pi(\hv)^2}\int_{x_0}^{X}\!\frac{x^3\,dx}{(x^2+m^2)^{3/2}},\\
			&\int\!\frac{x^3\,dx}{(x^2+m^2)^{3/2}}=\frac{x^2+2m^2}{\sqrt{x^2+m^2}},
		\end{align}
	\end{subequations}
	with $x_0=\hv k_0=0$ for $|\mu|\le|m|$ and $\sqrt{x_0^2+m^2}=|\mu|$ otherwise. The lower limit gives $2|m|$ or $(\mu^2+m^2)/|\mu|$, respectively, which is Eq.~\eqref{eq:flavor}. Expanding for $|m|\ll X$ gives $G=X-2|m|+3m^2/2X+O(m^4/X^3)$, which leads to Eq.~\eqref{eq:split}.

\section*{Acknowledgments}
		This work was supported by Hue University under the Core Research Program, Grant No. NCTB.DHH.2025.17.
		\section*{Conflicts of interest}
			There are no conflicts to declare.	
		\section*{Data Availability Statement}
The data that support the findings of this article are not publicly available. The data are available from the authors upon reasonable request.
}
	\bibliography{refs}
	
\end{document}